\ifdefined\pdfminorversion\pdfminorversion=7\relax\fi
\documentclass[10pt,journal,compsoc]{IEEEtran}
\usepackage{amsmath,amssymb,amsthm,graphicx,booktabs,multirow,array,enumitem,url,xcolor}
\usepackage[T1]{fontenc}
\usepackage{cite}
\usepackage{microtype}
\usepackage{balance}
\usepackage{stfloats}
\newcommand{\E}{\mathbb E}
\newcommand{\R}{\mathbb R}

\newcommand{\mc}[1]{\mathcal{#1}}
\begin{document}
\title{Information Placement and Collective Inference in Networks}
\author{Sanjukta Krishnagopal%
\thanks{S. Krishnagopal is with the Department of Computer Science, University of California, Santa Barbara, CA, USA. ORCID: 0000-0002-1556-404X.}}
\maketitle
\begin{abstract}
Collective inference depends not only on how agents are connected, but also on where their information is located. We investigate this relationship in decentralized inference, where agents exchange private information to estimate a shared hidden state. By reassigning identical measurements across fixed communication networks, we isolate the effect of information placement. Across 96 graph instances from eight network families, clustering similar specialists increases pooled mean reconstruction error by 56.9\% relative to random placement after 120 communication rounds. The largest penalties occur in locally connected and modular networks, suggesting that timely access to complementary evidence is important for accurate inference. Consistent with this explanation, measures of accessible sensing information explain about 1.8 times as much variation in placement effects as immediate cross-specialty connections. We derive an exact expression for expected finite-time error in decentralized gradient descent and use it to guide specialist placement. We further demonstrate how task-aware network rewiring can improve inference without adding communication links. Finally, we show that group composition affects inference even when weighted pairwise network representations are identical. Together, these findings reveal a fundamental principle of collective intelligence: performance depends on where information resides, how it travels, and how agents combine it.
\end{abstract}


\section{Introduction}

A network connection is useful only if it brings information an agent needs. Agents surrounded by similar expertise may learn little from further exchanges; access to complementary measurements can change what they can infer. In decentralized systems, agents must assemble incomplete information through local exchanges. The speed and accuracy of that inference depend in part on where the information starts.

Network connectivity and communication efficiency are central to consensus and decentralized optimization \cite{olfati2007,kempe2003,boyd2006,nedic2018}. While previous work has examined how network structure interacts with differences in agents' local data \cite{lebars2023,huang2022,yuan2023}, the consequences of placing the very same information at different vertices remain less clear. Here, we study this effect by holding the network and the available measurements fixed while varying their assignment to agents.

We investigate decentralized inference from noisy, complementary measurements of a shared hidden state. Moving intact measurement bundles among the vertices of fixed networks isolates their placement effect on finite-time reconstruction. Across eight network families, we examine when placement matters, how access to complementary information explains the differences, and whether task-aware placement and rewiring can improve performance. We also study how the membership of collaborating groups affects which evidence can be combined.

The paper makes three contributions: \emph{(1) Information placement and collective performance:} matched experiments quantify the effect of distributing complementary measurements across network structures. \emph{(2) Finite-time characterization and network design:} task-aware access measures, an exact expected-error expression for decentralized gradient descent, and a lower bound based on inaccessible sensing directions inform specialist placement and network rewiring. \emph{(3) Higher-order collaboration:} group-inference experiments show that identical weighted pairwise projections can yield different performance when groups combine different specialists.

\section{Related Work}

A substantial literature explains how network structure shapes communication, consensus, and decentralized optimization. Sensor selection and information design consider which observations are needed for accurate estimation, while studies of collective problem solving examine how diverse knowledge contributes to group performance. We draw on these areas to study how the assignment of a fixed set of measurements to network vertices affects inference.

\subsection{Communication and distributed optimization}

Consensus and gossip algorithms establish how connectivity and mixing weights affect information exchange \cite{olfati2007,kempe2003,boyd2006}. Algebraic connectivity and mixing time provide established criteria for communication-network design \cite{fiedler1973,ghosh2006,boyd2004}. Local objectives, update rules, and communication frequency also shape decentralized optimization, as shown by dual averaging, exact consensus, and accelerated methods \cite{duchi2012,shi2015,scaman2017,nedic2018}. These results motivate our spectral-gap baseline. But a graph-level mixing score cannot distinguish two placements of the same measurements on the same graph.

Recent studies examine interactions between network topology and heterogeneous local data. Le Bars \emph{et al.} investigate topology learning informed by neighborhood heterogeneity \cite{lebars2023}; Huang \emph{et al.} analyze sample-induced topology \cite{huang2022}; and Yuan \emph{et al.} study topology dependence when heterogeneity effects are reduced \cite{yuan2023}. Our experiments instead keep the graph, observations, and algorithm fixed while relocating the measurement bundles. We also compare task-aware placement with an objective based on neighborhood sensing heterogeneity.

\subsection{Information distribution and specialization}

Sensor selection and information-design methods choose observations to improve estimation under a sensing budget \cite{krause2008,joshi2009,shamaiah2010}. Classical submodular maximization theory provides guarantees for suitable selection objectives \cite{nemhauser1978}; we do not assume that our placement objectives are submodular. Here, every observation is retained; the question is where it enters the network. Research on diversity and collective search likewise shows that the composition and organization of different capabilities can influence group performance \cite{hong2004,lazer2007}, although our outcome is finite-time reconstruction error rather than search performance.

Network structure determines how these observations can spread. Random, degree-heterogeneous, small-world, and geometric network models describe different patterns of connectivity \cite{erdos1959,chung2002,barabasi1999,watts1998,newman2003,penrose2003}; blockmodels and community detection characterize modular structure \cite{holland1983,girvan2002,fortunato2010,newmanmix2002}. Betweenness centrality helps identify vertices positioned along network paths \cite{brandes2001}, while research on weak ties and social diffusion examines the roles of bridging links and repeated local contact \cite{granovetter1973,centola2007,centola2010,watts2002}. These perspectives motivate our comparison across network families, while the matched assignments isolate the effect of where complementary sensing information begins.

\subsection{Higher-order collaboration}

Pairwise edges do not always specify which agents take part in a joint interaction. Higher-order network models represent group membership directly, including interactions that may be lost under pairwise projection \cite{benson2016,battiston2020}. Multilayer network models similarly distinguish different kinds of relationships \cite{kivela2014,mucha2010}; models of simplicial contagion illustrate how group interactions can affect dynamics \cite{iacopini2019}. We examine a different task: inference by authorized groups of complementary specialists. By comparing group structures with identical weighted pairwise projections, we isolate the role of membership in determining which measurements are combined. Table~\ref{tab:related} summarizes the distinction between this study and the related design problems.

\begin{table*}[!t]
\centering\footnotesize
\caption{Related research and the design variable studied. The methods address complementary questions about networked inference; distinctions concern the intervention and outcome, not a ranking of prior contributions.}
\label{tab:related}
\begin{tabular}{p{.22\textwidth}p{.31\textwidth}p{.35\textwidth}}
\toprule
Research direction & Main design or analytical focus & Connection to the present study \\
\midrule
Consensus and decentralized optimization \cite{boyd2006,nedic2018} & Mixing matrices, convergence, and communication cost & We measure finite-round reconstruction error for several placements on the same fixed graph. \\
Data-heterogeneity-aware topology design \cite{lebars2023,huang2022} & Adapting network interaction to locally different objectives & We hold the edges fixed while relocating the same sensing bundles; an adapted neighborhood-covariance score provides a comparison. \\
Sensor selection and information design \cite{krause2008,joshi2009} & Choosing observations to acquire under a sensing budget & All observations are preserved; their network locations are the decision variables. \\
Higher-order network models \cite{benson2016,battiston2020} & Group membership and interactions beyond pairs & A controlled group-inference test shows what pairwise projection leaves unspecified. \\
\bottomrule
\end{tabular}
\end{table*}

\section{Model and Methods}
\subsection{Measurement model and specialization}
Let $G=(V,E)$ be a connected, undirected communication graph with $N=|V|$ vertices. Agents seek to estimate a shared state $\theta\in\R^d$ from private measurements
\begin{equation}\label{eq:measurement}
y_i=a_i^\top\theta+\epsilon_i,\quad i\in V.
\end{equation}
Each agent observes only its own sensing vector $a_i$ and response $y_i$; the noise $\epsilon_i$ is zero-mean and has standard deviation $\sigma_i$. In the primary benchmark, $d=8$, and agents belong to four specialist categories. Each category primarily measures one of four nonoverlapping coordinate pairs, with weak contributions from the other coordinates. No single scalar measurement can identify the full state. The pooled sensing matrix has full column rank in the analyzed instances, so the state is identifiable from the combined measurements in the absence of noise.

The state is generated by drawing $u\in\R^8$ from a standard Gaussian distribution and setting $\theta=\sqrt{8}\,u/\|u\|_2$. Hence $\|\theta\|_2^2=8$, giving an average squared coordinate magnitude of one. Each agent's information is a \emph{bundle} $b_i=(s_i,a_i,y_i,\sigma_i)$, where $s_i$ is its specialty and $\sigma_i$ is its measurement-noise standard deviation; both the noise parameter and its realized observation move with the bundle. Here and below, vertex-indexed variables refer to bundles after assignment. A placement $\pi$ assigns these pre-generated bundles to graph vertices without changing the multiset $\mc B=\{b_1,\ldots,b_N\}$. Changing the placement therefore differs from changing the number of agents in each specialty, which would alter the pooled sensing information.

\subsection{Decentralized inference}
Each agent maintains an estimate $z_i^t\in\R^d$. At each round, it mixes the estimates received from neighboring agents and adjusts its own estimate using the error in its private measurement. Let $W\in\R^{N\times N}$ be the symmetric Metropolis mixing matrix: for adjacent $i\ne j$, $W_{ij}=1/(1+\max\{\deg(i),\deg(j)\})$; nonneighbor off-diagonal entries are zero, and $W_{ii}=1-\sum_{j\ne i}W_{ij}$. Thus $W$ is row-stochastic. With step size $\eta$ and ridge coefficient $\lambda$, decentralized gradient descent (DGD) follows
\begin{equation}\label{eq:dgd}
z_i^{t+1}=\sum_{j=1}^N W_{ij}z_j^t-\eta\left[a_i(a_i^\top z_i^t-y_i)+\lambda z_i^t\right].
\end{equation}
We initialize $z_i^0=0$ and use step size $\eta=0.22$ and regularization $\lambda=0.025$ throughout. Reconstruction is evaluated after $T\in\{40,120,240\}$ rounds. The per-coordinate mean squared reconstruction error is
\begin{equation}\label{eq:loss}
L_T(G,\pi)=\frac{1}{Nd}\sum_i\|z_i^T-\theta\|_2^2.
\end{equation}
An offline centralized ridge estimate is computed for evaluation only; agents do not have access to it or exchange globally scored candidate solutions. Since the graph and update protocol are fixed within a placement comparison, the communication budget is unchanged. Each round sends one $d$-scalar estimate per directed edge, for a total of $2|E|dT$ scalar transmissions through round $T$.

\subsection{Information placement}
\begin{figure*}[!t]
\centering\includegraphics[width=.86\textwidth]{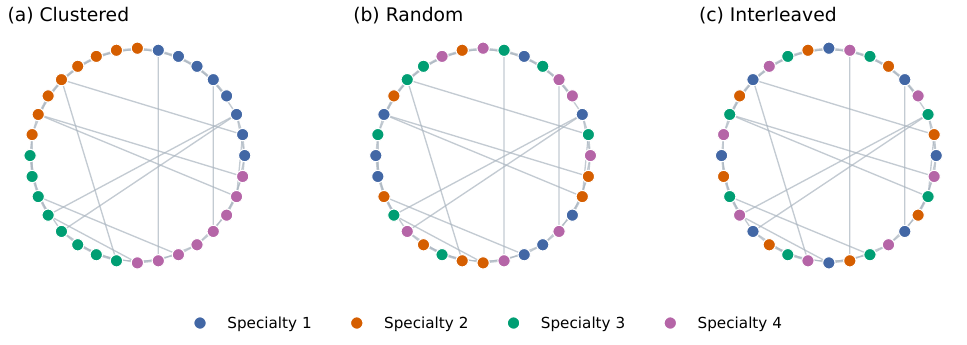}
\caption{\textbf{Same connections, different placement of expertise.} An illustrative fixed small-world communication network is shown under (a) clustered, (b) random, and (c) interleaved specialist assignments. Colored vertices represent four sensing specialties; the edges and node coordinates are identical across panels. The figure shows the placement intervention; numerical results use the network ensembles described in the experimental design.}
\label{fig:design}
\end{figure*}

The intervention is deliberately narrow: generate a graph and its measurements once, then change only which vertices receive the measurement bundles. The specialty label, sensing direction, and observed response move together, preserving the pooled estimation problem while changing which vertices supply each local gradient. Network edges, observations, update parameters, and communication resources are held fixed. Thus, within each matched comparison, any difference in reconstruction error arises from the assignment of measurements to the network (Fig.~\ref{fig:design}).

\section{Experimental Design}
\subsection{Network families}
We evaluate information placement across eight graph families with different connectivity patterns. Rings and tori emphasize local exchange, small-world networks add shortcuts, and modular networks introduce community bottlenecks. Random regular, Erd\H{o}s--R\'enyi, geometric, and bipartite graphs provide further variation in neighborhood structure. For each family, we generate six independently seeded graphs at each size $N\in\{48,96\}$, yielding 96 graph instances. Comparisons are made within each graph, without changing its topology.

\subsection{Placement strategies}
We compare four assignments of the same collection of measurement bundles. The \emph{random} baseline uniformly permutes bundles across vertices, preserving the number of agents in each specialty. The \emph{clustered} strategy groups like specialties in consecutive vertex-index blocks; the \emph{interleaved} strategy cycles through the four specialties along that ordering. These two strategies use vertex indices, not graph distance. The fourth, \emph{mixed-edge placement}, explicitly uses the graph and starts from a random assignment, seeking more edges between different specialties. Figure~\ref{fig:design} illustrates the contrasting assignments.

Mixed-edge placement seeks to increase the cross-specialty edge count
\begin{equation}\label{eq:hetero}
H(G,s)=\sum_{\{i,j\}\in E}\mathbf{1}[s_i\ne s_j].
\end{equation}
Starting from its random assignment, it proposes 300 random vertex-pair swaps and accepts those that do not decrease $H$, including ties; $s=(s_1,\ldots,s_N)$ denotes the specialty labels currently assigned to vertices. The criterion uses specialty labels and edges, not the hidden state, response values, or reconstruction error. Because vertex indices need not correspond to graph neighborhoods, Appendix~\ref{app:ablations} also reports graph-traversal clustering and randomized-label controls.

\begin{figure*}[!t]
\centering\includegraphics[width=.85\textwidth]{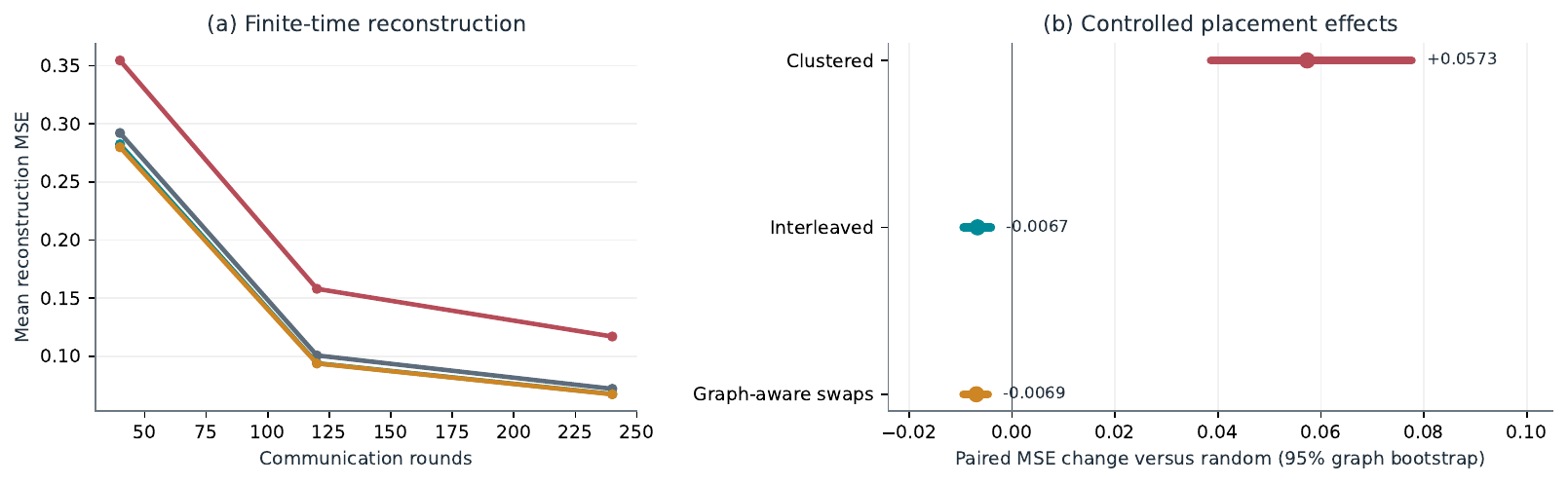}
\caption{\textbf{Matched-data placement effects.} (a) Mean reconstruction error across 96 graph instances and two Gaussian-noise settings at three communication horizons. (b) Paired changes relative to balanced random placement at $T=120$, with graph-instance bootstrap 95\% intervals. Positive values indicate worse performance. Graph, observations, and communication resources are fixed within comparisons.}
\label{fig:primary}
\end{figure*}

\subsection{Evaluation and statistical analysis}
We use two Gaussian measurement-noise settings. In the \emph{homogeneous} setting, every agent has standard deviation $\sigma_i=0.10$. In the \emph{heterogeneous} setting, each bundle independently has $\sigma_i=0.35$ with probability $0.25$ and $\sigma_i=0.07$ otherwise. These values are standard deviations, not variances; each bundle's noise realization and noise parameter remain attached when it is reassigned. Each placement uses matched observations within a setting.

We measure reconstruction error after 40, 120, and 240 communication rounds, with the primary contrasts against random placement at $T=120$. The 96 graph--data instances are the independent units: paired contrasts are averaged across the two noise settings within each instance, and graph instances are bootstrap-resampled for confidence intervals. We apply Holm adjustment to the three primary paired tests. Further statistical and sensitivity analyses appear in Appendix~\ref{app:ablations}. Table~\ref{tab:design_overview} distinguishes the primary study from the separate experiments reported later.

\begin{table}[!t]
\caption{Experimental protocols and independent replication units. Results are not pooled across protocols.}
\label{tab:design_overview}
\centering\scriptsize\setlength{\tabcolsep}{2pt}
\begin{tabular}{p{.34\columnwidth}p{.32\columnwidth}p{.21\columnwidth}}
\toprule
Question & Intervention & Independent units \\
\midrule
Placement on fixed graphs & Permute identical bundles & 96 graph instances \\
Risk-guided placement and rewiring & Separate matched searches & 24 graphs per study \\
Cost/model-sensitivity pilot & Proposals or 0.16 s search & 16 graph instances \\
Group membership vs dyads & Paired task realization & 500 trials / setting \\
\bottomrule
\end{tabular}
\end{table}

\section{Placement Effects}
\subsection{Overall placement effects}
Concentrating similar specialists can be costly, even when nothing else changes. At 120 rounds, clustered placement yields a mean per-coordinate MSE of $0.1580$, versus $0.1007$ under random placement---a $56.9\%$ increase in the ratio of pooled means, despite identical networks, measurements, and communication budgets. By contrast, interleaved and mixed-edge placement reduce MSE to $0.0940$ and $0.0938$ (Fig.~\ref{fig:primary}), improvements of $6.6\%$ and $6.9\%$ relative to random placement.

All three paired contrasts with random placement have confidence intervals excluding zero (Appendix~\ref{app:ablations}). Interestingly, interleaving performs almost identically to the more elaborate mixed-edge strategy (paired $p=0.81$): a simple distribution of specialties can be as effective as optimizing cross-specialty contact in this experiment. As a decisive control, the centralized estimator returns the same solution under every assignment to numerical precision. Thus, the observed differences reflect how the decentralized updates use the information within 120 rounds, not how much information the population possesses.

\subsection{Dependence on network structure}
The penalty is large, but it is not universal across network families (Fig.~\ref{fig:newmechanism}A). At 120 rounds, clustered-minus-random MSE reaches $0.260$ on rings and $0.144$ on modular graphs, compared with $0.063$ on small-world graphs; several other families show little penalty or a slightly negative difference. \emph{Where specialists are concentrated matters most when network structure limits the timely exchange of complementary measurements.}

The largest penalties occur in structures with local paths or community bottlenecks. On a ring, for example, agents within an index-based specialty block initially exchange similar sensing information, while complementary directions must travel farther. This pattern is consistent with delayed access to complementary measurements, a mechanism investigated in Section~6, rather than establishing it on its own. Because clustering follows vertex indices, its relation to graph neighborhoods also matters; the breadth-first clustering and relabeling controls in Appendix~\ref{app:ablations} assess that dependence.

The variation is substantial even within graph families: clustering raises error in 60 of 96 instances, and excluding rings lowers its mean penalty from $0.0573$ to $0.0283$ MSE. This variation points to a sharper question: which sensing directions can reach each agent soon enough to change its estimate?

\section{Predicting Placement Effects}
\subsection{Task-aware information access}
The graph-family contrasts suggest a mechanism beyond specialist labels: performance depends on whether complementary sensing directions become locally accessible. We test whether the information carried along multi-step communication paths predicts placement-dependent error better than simply counting edges between unlike specialists.

We propagate the sensing information initially assigned to vertices through four steps of the communication matrix. With $P=W^4$, define $F_i=\sum_jP_{ij}a_ja_j^\top$. This positive semidefinite matrix summarizes weighted coverage of state directions at vertex $i$: its eigenvalues indicate which directions are well represented and which remain poorly covered. It is an information-access \emph{proxy}, not the exact information incorporated into a DGD estimate after four rounds. We use three features: the mean $\log\det(I_d+F_i)$, the mean smallest eigenvalue of $F_i$, and the mean agent-wise minimum arriving specialty mass $N^{-1}\sum_i\min_{k}\sum_jP_{ij}\mathbf1[s_j=k]$, where $k$ ranges over the four specialist categories and $I_d$ is the $d\times d$ identity matrix. They depend on the graph and sensing directions but not on observed responses or the hidden state.

\begin{figure*}[!t]
\centering\includegraphics[width=.95\textwidth]{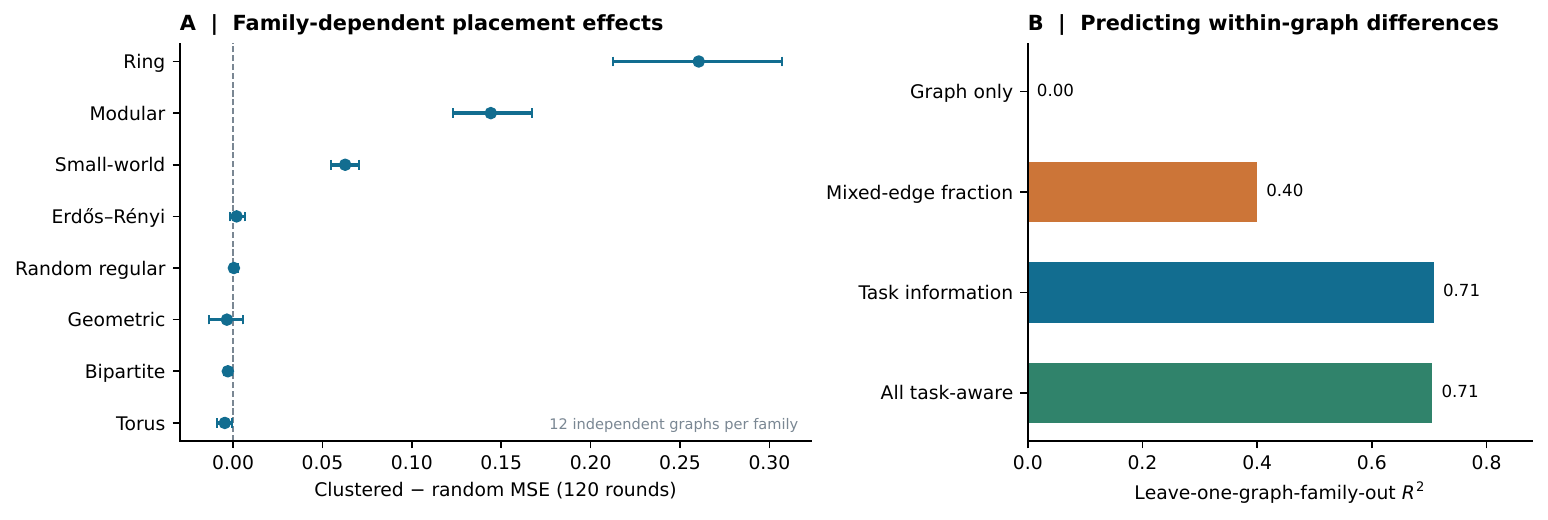}
\caption{\textbf{Topology moderates placement effects, and task information helps predict them.} (A) Clustered-minus-random 120-round DGD error by graph family (12 graphs per family; graph-instance bootstrap 95\% intervals). (B) Leave-one-graph-family-out prediction of within-graph deviations across four placements. Graph-only descriptors cannot distinguish placements on the same graph; task-aware predictors use sensing directions without responses or target states. Panel B reports $R^2$ for prediction of within-graph placement deviations.}
\label{fig:newmechanism}
\end{figure*}

The predictive comparison is clear: access to task-relevant sensing directions is more informative than immediate cross-specialty contact. Across held-out graph families, the task-aware features achieve $R^2=0.708$ for within-graph 120-round MSE deviations, versus $0.400$ for mixed-edge fraction (Fig.~\ref{fig:newmechanism}B). Adding mixed-edge fraction gives $R^2=0.705$, no improvement over the task-aware features alone. \emph{What flows through the network is more informative about placement performance than the count of links between different labels.} This is predictive evidence consistent with the proposed explanation, not proof of a causal mechanism.

Errors and predictors are centered across the four placements of each graph before ridge regression. Thus, $R^2$ describes \emph{relative placement effects within a graph}, not absolute reconstruction accuracy across graphs; graph-only descriptors are constant within each comparison. Further fitting details and predictive checks appear in Appendix~\ref{app:ablations}.

\section{Finite-Time Error Analysis}
\label{sec:theory}
Prediction alone does not provide a design criterion. The quadratic DGD model allows a stronger step. Because the local objectives are quadratic, their updates form a linear recurrence from which we can calculate \emph{exact expected reconstruction error at any finite horizon} for the specified algorithm. This moves the analysis from a placement descriptor to a criterion that can directly compare assignments.

\subsection{Expected DGD error}
Write $y_i=a_i^{\mathsf T}\theta+\varepsilon_i$, with $\E\theta=0$, $\operatorname{Cov}(\theta)=I_d$, and independent zero-mean measurement errors with $\operatorname{Cov}(\varepsilon)=\Sigma=\operatorname{diag}(\sigma_1^2,\ldots,\sigma_N^2)$. The entries are \emph{variances}: the two Gaussian-noise settings in Section~4 use the corresponding squared standard deviations. The theorem requires only these second moments, not Gaussianity. The isotropic fixed-norm state distribution in our experiments satisfies the assumed state moments.

Let $I_d$ denote the $d\times d$ identity, $\mathbf1_N$ the $N$-vector of ones, and $J=\mathbf1_N\otimes I_d\in\R^{Nd\times d}$ replicate the state at all vertices; $\otimes$ denotes the Kronecker product. Define the one-step DGD operator $M_\pi$ and the accumulation operator $K_T$ by
\begin{align}
M_\pi &= W\otimes I_d-\eta\operatorname{blockdiag}_{i=1}^{N}(a_i a_i^{\mathsf T}+\lambda I_d),\\
K_T &= \eta\sum_{s=0}^{T-1}M_\pi^s.\label{eq:KT}
\end{align}
Let $C\in\R^{Nd\times d}$ stack the blocks $a_i a_i^{\mathsf T}$, and let $E\in\R^{Nd\times N}$ inject the noise inputs, with column $i$ equal to $a_i$ in block $i$ and zero elsewhere. The stacked local gradient inputs are $C\theta+E\varepsilon$. Thus $M_\pi$ propagates stacked estimates for one round, and $K_T$ accumulates local inputs over $T$ rounds. All these operators are determined by the graph, placement, and sensing model.

\noindent\textbf{Theorem 1 (Exact finite-time DGD risk).} \emph{With zero initialization and the DGD update in (\ref{eq:dgd}), conditional on the graph, assigned sensing directions, and noise variances, the expected per-coordinate reconstruction error after $T$ updates is}
\begin{equation}\label{eq:exactdgd_risk}
\boxed{\mathcal R_T(G,\pi)=\frac{\|K_TC-J\|_F^2+\|K_TE\Sigma^{1/2}\|_F^2}{Nd}.}
\end{equation}
The expression separates two sources of finite-time error: the first term measures finite-round reconstruction error, including residual regularization bias, while the second measures observation noise propagated through the updates. Indeed, from $z^{t+1}=M_\pi z^t+\eta(C\theta+E\varepsilon)$ and $z^0=0$, we obtain $z^T=K_TC\theta+K_TE\varepsilon$. Subtracting $J\theta$ and taking the expected squared norm proves the formula (Appendix~\ref{app:proofs}). This is an \emph{expected} risk, not the realized loss of a single noisy task. Unlike a graph's spectral gap, both terms can change when measurement bundles are reassigned.

\subsection{Limits imposed by local information}
The recurrence also identifies a finite-horizon information limit. After $T$ zero-initialized DGD updates, the estimate at vertex $i$ can depend only on measurements within graph distance $T-1$. Let $\mathcal N_i(T-1)$ be the vertices at distance at most $T-1$ from $i$, and let $r_i(T)=\operatorname{rank}\{a_j:j\in\mathcal N_i(T-1)\}$ denote the dimension spanned by their sensing vectors. Under the rotationally symmetric, fixed-norm state distribution, unobserved orthogonal directions have conditional mean zero.

\noindent\textbf{Corollary 1 (Finite-time information obstruction).} \emph{For that state distribution, any estimator at vertex $i$ depending only on these locally accessible observations obeys}
\begin{equation}\label{eq:rank_obstruction}
\frac1{Nd}\sum_{i=1}^N\E\|\widehat\theta_i^T-\theta\|_2^2\ \ge\ \frac1{Nd}\sum_{i=1}^N(d-r_i(T)).
\end{equation}
For example, if the accessible measurements span five of eight coordinates, at least three units of expected squared error remain before normalization, even for an optimal local estimator. This is a limitation from missing directions, not a prediction of attained DGD error. The $T-1$ dependence radius applies to the stated DGD recurrence; other raw-message protocols can have a radius of $T$. The derivation and scope appear in Appendix~\ref{app:proofs}.

\emph{The rank bound can vanish even while finite-time reconstruction error remains positive}, once all directions become accessible. The exact risk formula continues to account for update weights, regularization, and noise. The results therefore capture complementary aspects of information placement.

\begin{figure}[!t]
\centering\includegraphics[width=.98\columnwidth]{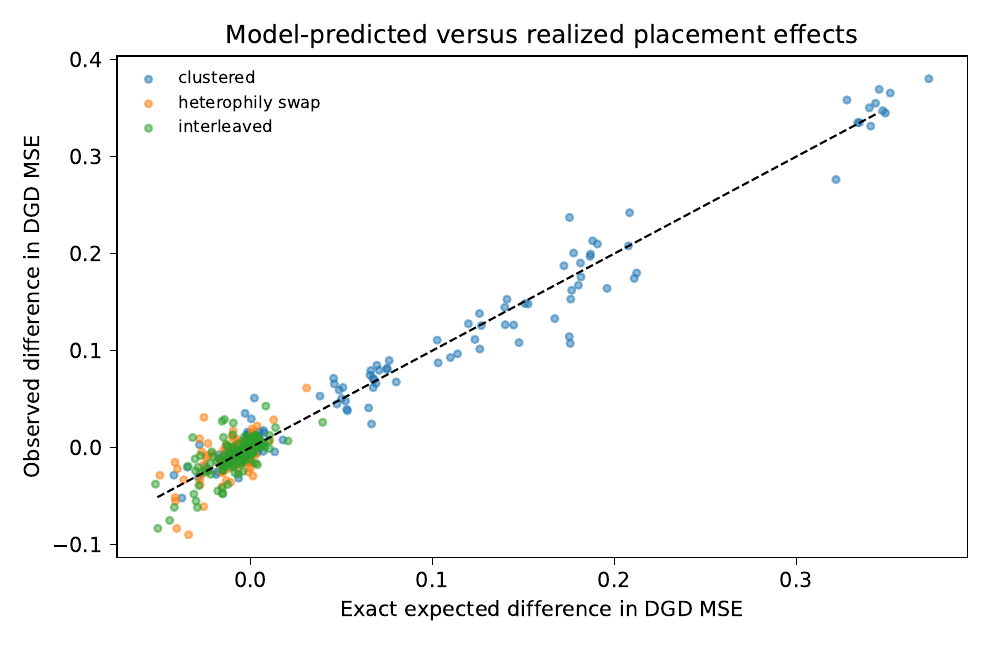}
\caption{\textbf{Exact finite-time risk and observed placement effects.} Expected placement contrasts from (\ref{eq:exactdgd_risk}) are compared with realized matched contrasts. Their agreement is a model-consistency check, not independent validation on a different inference algorithm.}
\label{fig:exactrisk}
\end{figure}

\section{Task-Aware Network Design}
\label{sec:design}
Information placement determines where evidence enters a network; communication topology determines the paths by which it reaches other agents. We examine both design choices under fixed resources: relocating complete measurement bundles on a fixed graph and rewiring links while leaving measurements in place.

\subsection{Risk-guided information placement}
The exact expression in Section~\ref{sec:theory} provides an objective for allocating bundles at a specified horizon:
\begin{equation}\label{eq:placementopt}
\pi^\star\in\arg\min_\pi\mathcal R_T(G,\pi).
\end{equation}
Here $\pi^\star$ denotes an ideal minimizing assignment over permutations of the fixed bundles, not an optimum certified by our local search. We approximate the choice through local search over swaps of entire bundles, scoring candidates from the graph, sensing model, noise covariances, and DGD parameters without using realized responses or hidden-state values.

The exact-risk criterion also proves useful as a design objective. In a separate 24-graph experiment, strategies start from the same placement and consider 80 candidate swaps. Risk-guided placement lowers realized 120-round MSE by $0.0180$ on average, compared with $0.0042$ for maximizing mixed-specialty edges (Fig.~\ref{fig:newdesign}A). All 24 graphs improve under the exact-risk criterion. This is a notable gain from selecting \emph{where the same measurements are placed}, although it requires more computation and a more detailed sensing model than the edge-count baseline.

\subsection{Task-aware network rewiring}
If measurements are fixed in place, the links themselves become a design variable. We use degree-preserving double-edge swaps, keeping each graph connected and preserving its degree sequence and edge count. The assigned measurements stay fixed. Unlike exact-risk placement, this design uses an accessible-information \emph{proxy}. At a design horizon $t$, define
\begin{align}
F_i(t)&=\sum_j (W^t)_{ij}x_jx_j^\top,\label{eq:F}\\
\Phi_t(G)&=N^{-1}\sum_i\log\det[I+F_i(t)],\label{eq:phi}
\end{align}
where $x_j=a_j$ is the sensing vector currently assigned to vertex $j$, $t=4$ is the design communication horizon used in the experiments, and $I$ is the $d\times d$ identity. The log determinant favors coverage of different state directions. We compare maximization of $\Phi_t$ against optimization of the mixing-matrix spectral gap and random valid rewiring, with 30 candidate proposals for each method. The spectral baseline uses the eigenvalue separation governing mixing of the symmetric matrix $W$; every accepted swap must preserve the degree sequence and connectivity.

\begin{figure*}[!t]
\centering\includegraphics[width=.94\textwidth]{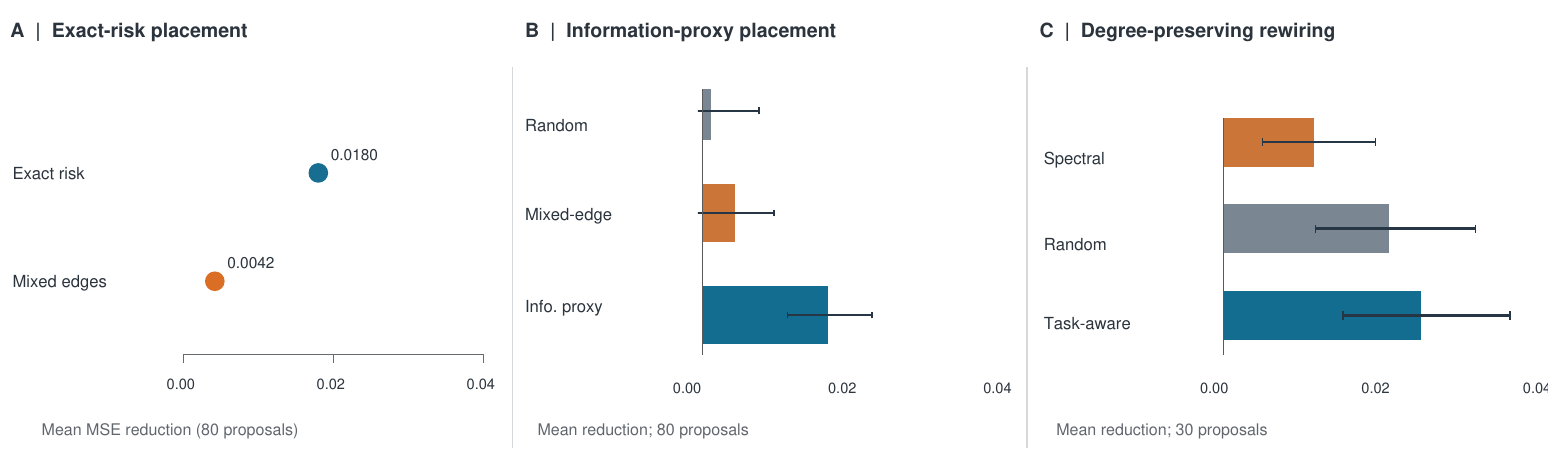}
\caption{\textbf{Separate task-aware design experiments at 120 DGD rounds.} Mean MSE reductions from each experiment's initial configuration (24 independent graphs per study). (A) Exact-risk placement versus mixed-edge placement: reported means only, because confidence intervals were not available in the archived figure. (B) Information-proxy placement with 80 proposals and (C) degree-preserving rewiring with 30 proposals, showing the original graph-bootstrap 95\% intervals. The three studies use different objectives or experimental samples; their improvement magnitudes should not be ranked across panels.}
\label{fig:newdesign}
\end{figure*}

The rewiring results show that the network can be improved even when every measurement stays put. Across 24 graph instances, task-aware rewiring reduces realized 120-round DGD MSE by $0.0248$, compared with $0.0207$ for random rewiring and $0.0114$ for spectral-gap rewiring (Fig.~\ref{fig:newdesign}C). Its paired advantage over random rewiring is $0.0040$ MSE on average, with a 95\% confidence interval excluding zero. These are separate optimization tasks with different proposal budgets, so the placement and rewiring gains should not be ranked against each other.

\subsection{Design trade-offs and applications}
More informative objectives generally require more model knowledge and computation. In a separate 16-graph placement study, the information-access proxy reduces MSE by $9.91\%$, compared with $7.25\%$ for a neighborhood-covariance objective motivated by heterogeneity-aware design \cite{lebars2023,huang2022} and $4.06\%$ for mixed-edge counting. Its advantage over neighborhood covariance is not statistically resolved in this sample. The proxy also leads under an equal-wall-clock search, but its benefit diminishes when assumed sensing directions are strongly perturbed. These comparisons concern a different objective from the exact-risk placement above; equal-time findings depend on implementation and hardware (Appendix~\ref{app:ablations}).

In an environmental-monitoring network, for example, different sensors may provide complementary measurements of temperature, humidity, and wind. Reassigning sensors or adjusting radio links could help those measurements reach local estimators within a short update window. This illustrates a possible use of the design criteria; all reported evaluations use simulated linear sensing tasks. In collaborations that require joint group computation, membership places a further constraint on which measurements can be combined.

\section{Information Placement in Higher-Order Networks}
\label{sec:higher}
Pairwise links determine who can exchange messages, but not necessarily which agents are authorized to combine their measurements as a group. In this setting, performance can depend not only on where complementary information resides, but also on which specialists belong to the same group. We examine that distinction using explicitly specified higher-order interactions \cite{benson2016,battiston2020,iacopini2019}.

\subsection{Group composition and inference}
We construct two collections of three-agent groups with identical weighted pairwise projections but different memberships. Each group estimates a separate three-dimensional state from scalar measurements; the three required coordinates are supplied by complementary specialties, and group estimates average observations by coordinate. The measurement-noise standard deviation is $0.2$, distinct from the primary DGD noise settings. This experiment isolates group membership rather than repeated DGD updates.

Crucially, the two group structures have the same weighted pairwise projection even though their memberships differ. Denoting them by $\mathcal H_A$ and $\mathcal H_B$, we have
\begin{align*}
\mathcal H_A&=\{012,034,135,245\},\\
\mathcal H_B&=\{013,024,125,345\},
\end{align*}
where $012$ represents the three-agent group $\{0,1,2\}$ (and similarly for other triples). The weighted pairwise projection counts how often each pair occurs together in a group. We repeat each six-agent motif twelve times, using paired latent states and noise realizations. Under fixed roles $(A,A,A,B,B,C)$, the distinction has a striking consequence: $\mathcal H_A$ contains 24 groups with all three required specialties, while $\mathcal H_B$ contains none. Across 500 task realizations, mean MSE is $0.274$ for $\mathcal H_A$ and $0.348$ for $\mathcal H_B$. Randomly reassigning the same roles makes the contrast approximately zero. \emph{The group members who can combine their information matter, even when every weighted pairwise connection is unchanged.} A separate dyadic-control simulation uses fresh task realizations and yields a similar motif contrast (Appendix~\ref{app:ablations}).

\subsection{Pairwise representations and group membership}
This distinction concerns group membership, not an inherent need for non-pairwise messages. In a dyadic control, two members transmit labeled scalar observations to a third authorized member, who computes exactly the same group estimate. What matters is that weighted pairwise projection alone need not specify which triples are authorized to combine measurements; once membership is known, pairwise messages suffice for this computation.

\begin{figure}[!t]
\centering\includegraphics[width=.99\columnwidth]{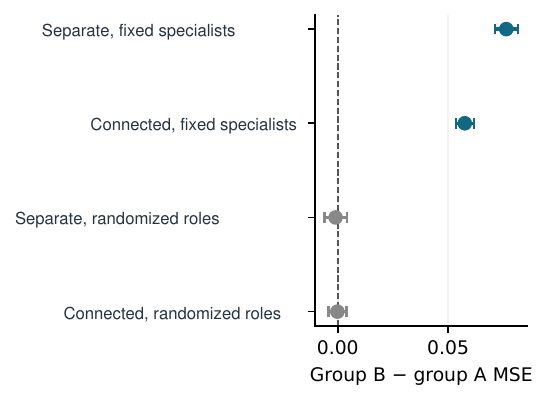}
\caption{\textbf{Group membership and inference.} Positive values favor hypergraph A. MSE difference between hypergraphs B and A with identical weighted pairwise projections, for separate and connected constructions and fixed or randomized specialty roles (500 paired realizations per setting; bootstrap 95\% intervals). When authorized membership is supplied, a two-delivery dyadic protocol reproduces the group estimator.}
\label{fig:hyperexperiment}
\end{figure}

The effect persists after joining twelve motifs into connected 72-agent group-incidence networks while preserving identical weighted pairwise projections. With fixed roles, the mean difference ($\mathcal H_B-\mathcal H_A$) remains $0.0575$ over 500 matched realizations; after role randomization, it is approximately zero (Fig.~\ref{fig:hyperexperiment}). These controls distinguish missing group-membership information from any intrinsic computational advantage of higher-order message passing.

Thus, pairwise communication determines routes for measurements, whereas authorized group membership also determines which measurements can be used jointly. Representing the appropriate constraint matters when evaluating collective inference.

\section{Discussion and Conclusion}

The same network can yield markedly different inference accuracy depending on where its measurements are placed. Our results demonstrate that rearranging the same measurements across a fixed network can substantially change inference accuracy, particularly when communication is limited or constrained by local and community structure. Importantly, these differences are not adequately explained by connectivity or specialist diversity alone. The task-relevant information that agents can access provides a more useful account of collective performance.

These differences can be understood and acted upon: information placement is a network-design variable. The exact finite-time error characterization provides a principled way to evaluate measurement assignments, while task-aware placement and rewiring offer complementary ways to improve inference without adding sensing or communication resources. The higher-order experiments extend this insight: even identical pairwise network representations can support different outcomes when the composition of collaborating groups differs.

These findings are established for controlled linear-inference tasks, and their application to more complex systems will depend on the inference algorithm, available sensing information, and communication constraints. The broader lesson is that \emph{effective collaboration requires the right information to reach the right agents in time---not merely more or better-connected edges.} Extending this perspective to nonlinear inference, adaptive networks, and real-world collaborative systems offers promising directions for future research.

\section*{Data and Code Availability}
Simulation code, experiment configurations, random seeds, and archived results are available at \url{https://github.com/chimeraki/collective-intelligence-in-networks}. Reproducibility details and implementation-dependent limitations are documented in the repository.

\section*{Acknowledgment and AI-Assistance Disclosure}
OpenAI ChatGPT was used to identify potentially relevant literature, assist with writing and executing simulation code, and draft and edit manuscript text, including the experimental, results, and discussion sections. AI assistance was not used to formulate the research question, develop the research methodology, or interpret the results. The author reviewed the methods, code, calculations, references, and manuscript, and accepts responsibility for the accuracy and integrity of the published work. This research received no external funding.

\appendices
\section{Proofs}\label{app:proofs}
\subsection{Proof of Theorem 1}
Stacking the local updates gives
\begin{equation}
 z^{t+1}=M_\pi z^t+\eta(C\theta+E\varepsilon).
\end{equation}
With $z^0=0$, repeated substitution and subtraction of the replicated target yield
\begin{equation}
 z^T-J\theta=(K_TC-J)\theta+K_TE\varepsilon.
\end{equation}
Write $A_T=K_TC-J$ and $B_T=K_TE$. Conditioning on the graph, assignment, and noise variances makes $A_T$ and $B_T$ deterministic. Since $\theta$ and $\varepsilon$ are independent and centered, the cross term $2\E[\theta^{\mathsf T}A_T^{\mathsf T}B_T\varepsilon]$ vanishes. Using $\operatorname{Cov}(\theta)=I_d$, $\operatorname{Cov}(\varepsilon)=\Sigma$, and the trace identity gives
\begin{align*}
\E\|z^T-J\theta\|^2
&=\E\|A_T\theta+B_T\varepsilon\|^2\\
&=\operatorname{tr}(A_TA_T^{\mathsf T})
 +\operatorname{tr}(B_T\Sigma B_T^{\mathsf T})\\
&=\|A_T\|_F^2+\|B_T\Sigma^{1/2}\|_F^2.
\end{align*}
Division by $Nd$ proves Theorem 1. Only the stated second moments are needed, not Gaussianity or an asymptotic limit.

\subsection{Proof of Corollary 1}
At $T=1$, the zero-initialized update uses only the agent's own observation. If the estimate after $T$ updates depends only on observations within $T-1$ hops, the next mixing step can add at most one hop, while the local-gradient term adds only the vertex's own observation. Induction gives a dependence radius of $T-1$ after $T$ DGD updates. Let $V_i$ be the span of the accessible sensing vectors and let $P_i^\perp$ be projection onto its orthogonal complement. The measurements depend only on the component of $\theta$ in $V_i$. For the uniform-on-the-sphere state distribution, reflection of $\theta$ across $V_i$ leaves its distribution, and the conditional distribution of the observations, unchanged because all accessible sensing vectors lie in $V_i$ and the measurement noise is independent. Therefore $\E[P_i^\perp\theta\mid\text{accessible observations}]=0$. For any estimator $\widehat\theta_i$ based on that information, orthogonal decomposition yields
\begin{align*}
\E\|\widehat\theta_i-\theta\|^2 &\ge \E\|P_i^\perp(\widehat\theta_i-\theta)\|^2\\
&=\E\|P_i^\perp\widehat\theta_i\|^2+\E\|P_i^\perp\theta\|^2\\
&\ge\operatorname{tr}(P_i^\perp)=d-r_i(T).
\end{align*}
The equality follows because the cross term between $P_i^\perp\widehat\theta_i$ (measurable from accessible observations) and $P_i^\perp\theta$ has expectation zero; the final equality uses $\operatorname{Cov}(\theta)=I_d$ and $\operatorname{tr}(P_i^\perp)=d-r_i(T)$. Summing over agents and dividing by $Nd$ gives Corollary 1. The bound concerns this DGD dependence radius, not unrestricted multi-round protocols.

\section{Additional Experiments and Ablations}\label{app:ablations}
\subsection{Placement and algorithm sensitivity}
A separate 48-graph control uses three graph seeds at each of $N\in\{48,96\}$ in all eight families, under both noise settings. Breadth-first clustering assigns consecutive specialty blocks along a traversal that starts at the lowest-indexed unvisited vertex; index clustering instead uses the original vertex order. At $T=120$ and $\eta=0.22$, their clustered-minus-random MSE increases are $0.0651$ and $0.0560$, respectively. Randomizing the vertex labels removes the systematic index-clustering penalty. The control also repeats DGD with $\eta=0.12$ at the same communication horizons; the clustering penalty persists. These comparisons show that the impact of index-based clustering depends on how vertex labels align with graph neighborhoods.

\subsection{Statistical analysis}
The primary study resamples 96 independent graph--data instances, preserving paired placements, Gaussian-noise settings, and horizons. Paired differences are averaged over noise settings within each instance. The 24-graph design comparisons likewise use graph-level pairs; group-inference experiments resample 500 matched task realizations per setting. All stated 95\% intervals are percentile bootstrap intervals. Holm adjustment applies to the three primary placement comparisons, not to every exploratory contrast.

At 120 rounds, clustered minus random MSE is $+0.05734$ (95\% interval $[0.03813,0.07805]$), interleaved minus random is $-0.00669$ ($[-0.00948,-0.00407]$), and mixed-edge swaps minus random is $-0.00692$ ($[-0.00948,-0.00470]$). Interleaving and mixed-edge swaps do not differ significantly ($p=0.81$); clustering raises error on 60 of 96 primary instances.

\subsection{Predictive validation}
The prediction study uses the homogeneous-noise outcomes at $T=120$ from all 96 graphs, with four unchanged-data placements per graph (384 observations). For each graph, the error and each feature are centered across the four placements. Features are the mixed-specialty edge fraction and three measures calculated using $P=W^4$: mean $\log\det(I+F_i)$, mean smallest eigenvalue of $F_i$, and mean minimum arriving specialty mass. In eight leave-one-graph-family-out folds, a \texttt{StandardScaler} and ridge regression with fixed penalty $\alpha=10$ are fitted on the seven training families and predict the held-out family. No hyperparameter is tuned on the test family. The reported $R^2$ is computed from all held-out predictions of within-graph MSE deviations; graph-only descriptors vanish under centering and provide a zero-prediction baseline. Thus this validation concerns \emph{relative placement effects}, not absolute MSE on unfamiliar graphs.

\subsection{Network design controls}
The distinct 24-graph placement study uses three $N=48$ graph seeds per family, both matched noise settings, and 80 proposed pair swaps from a common random assignment. Random swaps are retained; mixed-edge and information-proxy searches retain nondecreasing scores (including ties). The latter maximizes $N^{-1}\sum_i\log\det(I+\sum_j(W^4)_{ij}a_ja_j^{\mathsf T})$. Random, mixed-edge, and proxy swaps change 120-round MSE by $-0.0011$, $-0.0043$, and $-0.0166$, respectively. Separately, the exact-risk search in Section~8.1 uses 24 homogeneous-noise graphs and 80 proposed swaps, retaining assignments that do not increase the expected DGD risk; it is not the proxy experiment.

The rewiring study also uses 24 $N=48$ graphs and both noise settings, but allows 30 proposed degree-preserving double-edge swaps per strategy. Invalid or disconnecting swaps are rejected, and $W$ is recalculated after an accepted change. Task-aware rewiring maximizes the four-step information score above; spectral rewiring maximizes the mixing-matrix gap $1-\max\{|\lambda_{\min}(W)|,|\lambda_2(W)|\}$, where $\lambda_2$ is the second-largest eigenvalue. The score-based searches accept strict improvements; random rewiring accepts valid proposals. Task-aware, random, and spectral rewiring reduce 120-round MSE by $0.0248$, $0.0207$, and $0.0114$. Placement and rewiring use different budgets and are not directly comparable interventions.

A separate cost study uses two new $N=48$ graphs per family (16 graphs), each with both noise settings. It compares 80 proposed swaps with a $0.16$-second search, measured from objective preparation through scoring. Swaps between equal specialties are skipped; other swaps are retained if their score does not decrease (up to $10^{-12}$ numerical tolerance). Percentage reductions are computed within matched graph/noise pairs, and uncertainty resamples the 16 graphs. Timing and proposal counts depend on hardware. The neighborhood-covariance comparator is
\begin{align}\label{eq:neighborhood_covariance}
H(\pi)&=-\frac1N\sum_i\left\|\sum_j W_{ij}Q_{\pi(j)}-\bar Q\right\|_F^2,\\
\bar Q&=\frac1N\sum_j Q_j,\qquad Q_j=a_ja_j^{\mathsf T}.
\end{align}
The proxy improves MSE by $9.91\%$, versus $7.25\%$ for neighborhood covariance and $4.06\%$ for mixed-edge counting. Its advantage over neighborhood covariance is $2.66$ percentage points (95\% interval $[-0.25,6.43]$), versus $5.85$ points ($[3.10,8.52]$) over mixed-edge counting; the former is not statistically resolved. The objective uses modeled sensing directions, not responses or realized errors. Adding independent Gaussian noise with standard deviation $0.7$ to each assumed sensing vector and renormalizing nearly removes the proxy's benefit while leaving actual measurements unchanged.

\subsection{Higher-order inference controls}
In the dyadic control, two members send tagged scalar measurements to a third, who computes exactly the coordinate-wise group estimator from the authorized observations. This requires two deliveries and specialty labels; group membership, rather than a uniquely higher-order arithmetic operation, determines which measurements may be combined. The connected construction joins twelve six-agent motifs through eleven bridge triads while preserving identical weighted pairwise projections.

For the separate motifs, $H_B-H_A$ is $0.0741$ (95\% interval $[0.0689,0.0794]$), versus $-0.0023$ ($[-0.0075,0.0031]$) under randomized roles. The dyadic-control run uses new tasks and gives respective contrasts of $0.07635$ and $-0.00104$. Connected 72-agent constructions give $0.0575$ ($[0.0535,0.0616]$) with fixed roles and $-0.0002$ ($[-0.0042,0.0039]$) after randomization. Each comparison uses 500 paired realizations with matched latent states and node-noise draws.

\end{document}